\documentclass{article}
\usepackage[utf8]{inputenc}
\usepackage[english]{babel}

\usepackage[letterpaper,top=2cm,bottom=2cm,left=3cm,right=3cm,marginparwidth=1.75cm]{geometry}

\usepackage{amsmath}
\usepackage{graphicx}
\usepackage[colorlinks=true, allcolors=blue]{hyperref}

\usepackage{booktabs}
\usepackage{siunitx}
\usepackage{amsmath}
\usepackage{array}
\usepackage{geometry}
\title{On Physics, Technologies, and Experimental Facilities:\\ A Personal Account of Global High-Energy Physics}
\author{J. Gao\\ Institute of High Energy Physics, CAS 
\\Yuquan Road 19, 100049, Beijing, China\\
and\\
School of Physics, Nanjing University\\
No. 22 Hankou Road, Nanjing 210093, China}

\begin{document}
\maketitle

\begin{abstract}
This paper presents a personal account and reflection on the evolution of physics, accelerator technologies, and large‑scale experimental facilities over recent decades, drawing on the author’s career experience within both Chinese and international high‑energy‑physics communities. Major developments including early Chinese accelerator projects, free‑electron‑laser R\&D, global linear collider studies, BEPC/BEPCII, the ILC related international collaboration, the success of LHC and the emergence of circular Higgs‑factory concepts such as CEPC and FCCee are reviewed with future perspectives. 
It is concluded that achieving important fundamental progress in sciences (specifically in physics), such as the discoveries of the Higgs boson and gravitational waves, requires long-term planning and sustained efforts. This encompasses theoretical imagination, technological innovation with industrialization, the development of experimental facilities, and experiments with international collaborations.
\par
\end{abstract}

\section{Introduction}
The curiosities about the unknown universe and the efforts to reveal its underlying principles reflect the noble nature of human beings. Amid the vast scientific activities and collective endeavors throughout human history, individual participation, contributions, and concrete experiences and feelings regarding science, technologies, and experimental facilities are always valuable both personally and collectively.
\par 
As modern scientific activities, physics research in China (famous for ceramic technologies, but opaque to light) started relatively late compared with Europe, where modern sciences, represented by Galileo, emerged in the early 17th century, with scientific instruments based on relevant key technologies, such as light transparent glass lens for observations, and the first Chinese Ph.D. in physics was Dr. Fuji Li from the University of Bonn, Germany, in 1907. Concerning the particle physics development in China, its history has been well studied and documented\cite{History}\cite{Physicstoday}.
\par
In this article, drawing on my personal scientific career and experience within the context of science and technology developments in China and worldwide, I offer a personal account and reflections on the rapid evolution of physics, technologies, and experimental facilities both in the past and in the future.   
\par
\section{The 1970s}
The engineering physics department of Tsinghua University in Beijing was established in Oct. 1956, among other goals, to match China's participation as a founding member state of the Joint Institute for Nuclear Research (JINR) established in March of 1956 in the USSR near Moscow, with about $20\%$ contributions and Ganchang Wang as JINR deputy director. In the late 1970s, there was a plan to build a 50 GeV proton synchrotron (Beijing Proton Synchrotron, BPS), an ambitious project at that time, in the suburb of Beijing (Changping district) and to complete the construction around 1987 by the Institute of High Energy Physics (IHEP), which was established in Feb. 1973 in Beijing, to distinguish itself from the other institutes dedicated to nuclear physics research. As part of the national efforts to echo this plan, the engineering physics department of Tsinghua University, after many years' suspension, resumed the recruitment of the students majoring in particle accelerators in 1978, and I was among these students. The students' first visit to IHEP in Oct. 1978 was unforgettable, beginning with a lab tour and followed by a lecture on the plan of this 50 GeV proton synchrotron by Jialin Xie\cite{Xie}, the BPS project director. Despite this project being suspended in 1979 and adjusted later, the students' passion towards a large high energy accelerator in China was never diminished even afterwards. Following the establishment of the diplomatic relation between China and USA on Jan. 1, 1979, more exchanges grew between the two countries. Specifically, after visiting USA in the early 1980s, the professors of Tsinghua University brought back visiting photos of modern particle accelerators in BNL, Fermilab and SLAC, which were beyond the students' imaginations only from the text books with high energy accelerators' parameter tables. 
\par
\section{The 1980s}
\begin{figure}[ht]
\centering
\includegraphics[width=0.8\linewidth]
{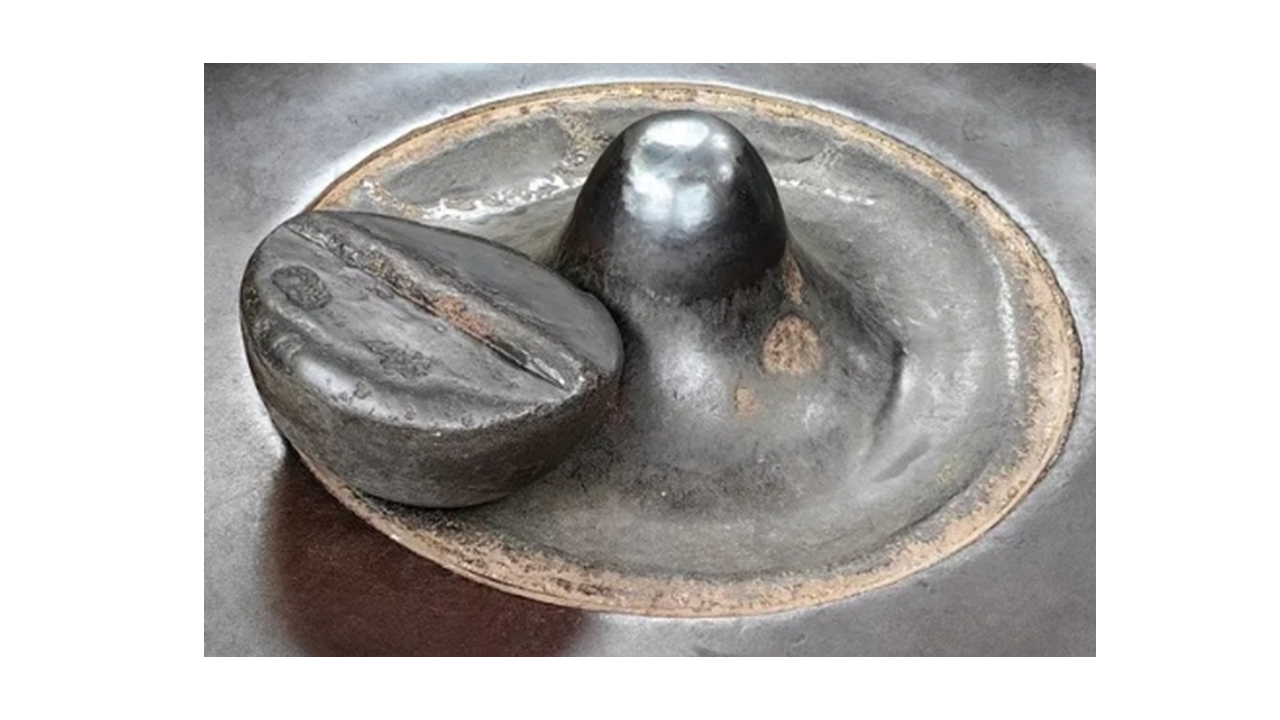}
\caption{\label{fig:3} A Higgs potential like game (dated 618?-1878) at the Ghost city of Fengdu county, Sichuan Province, China. }
\end{figure}

Before the graduation, there were various practices and exercises on the different accelerators, such as the betatron and the cyclotron, etc., at different labs and institutes around China. In the summer of 1982, on the way to a nuclear institute of Sichuan University equipped with a cyclotron of 26 MeV, I encountered and remembered a Higgs potential like game as shown in Fig. \ref{fig:3} in the Ghost city of Fengdu county, Sichuan Province, China. It seems to me that the underlying principles of the Universe always reveal themselves to human beings in one way or another, just as in this specific game. 
\par
My undergraduate thesis research work was conducted at IHEP in 1983 on the precise measurement of the electric field distribution on the axis of a side coupled high gradient standing wave S-band electron linac structure, through experiments with the new perturbation formulae to be derived and verified. The nature of this research work is to extract the true physical values by taking into account the environmental contributions through the measurement. Specifically speaking, the image charge induced by the perturbation object (either dielectric or metallic ones) on the cavity wall will create additional electric field superposing on the true electric field to be measured, and my new perturbation formulae should take this effect into account and find out the true values precisely\cite{Slater}. It was realized later that a similar nature of research exists in particle physics experiments when radiative corrections in the vacuum have to be taken into account.
\par
In the 1980s, the technologies for fabricating integrated circuits were very demanding, and there were intense competitions to reduce the lithography line width, as it is today. 
To avoid the diffraction limitation of the electron beam, a needle type gallium ion source was used in a newly designed sub-micron electrostatic focusing lens system to reach the goal experimentally, which was the subject of my master’s thesis at Tsinghua University in 1983. To improve the focusing quality and flexibility of a traditional three-electrode Spear-type electrostatic lens system, a new four-electrode electrostatic lens system was proposed in my master’s thesis which was designed by using the charge density method\cite{Charge}, and a 1nA $\rm Ga^+$ beam with a spot size of 0.057 $\rm \mu$m was successfully obtained in experiments\cite{Lens} in 1986, which was very advanced at that time. The innovative design and the successful experience in this work have proven very useful in my subsequent research by always keeping a free and innovative state of mind.
Nowadays, the EUV lithography technology assessed in 1997 and adopted in 2001 by ASML\cite{EUV} for the industrial applications has become the mainstream approach for nanometer-scale patterning, and the evolution of lithography technology over the past several decades is obvious, much like technological evolution in other fields, driven by higher and higher requirements and continuous innovations.      
\par
Concerning the high energy accelerator development in China\cite{Review}, on 17 March 1981, in a meeting at the Fermi National Accelerator Laboratory (FNAL) initiated by T.D. Lee between China and USA on high energy physics collaboration, during discussions, Wolfgang K. H.
Panofsky from SLAC proposed to the Chinese delegation a 2.2 GeV electron positron collider (which is later adopted and called the Beijing Electron Positron Collider, BEPC, with Jialin Xie as the first BEPC Project director). On 7 October 1984, the BEPC foundation was laid by Xiao Ping Deng, and the BEPC's first collision was realized in October 1988. The impact of the transition from BPS as a fixed target machine to BEPC as a collider is profound both for the rich physics with important achievements, such as the precise measurements of the $\tau$ mass and the $R$ values, and the discovery/confirmation of the glueball\cite{BESIII2011}\cite{Glueball}, and for the sustainable development towards future, with CEPC as a Higgs factory, for example\cite{Vision}\cite{BEPCII-CEPC}. The unique feature of BEPC is its dual operation modes both for high energy physics experiments and synchrotron radiation applications, with BEPC as the first synchrotron radiation facility in China, followed by other dedicated facilities, such as the synchrotron radiation light sources in Hefei of 800 MeV (1989), in Shanghai of 3.5 GeV (2007), and the newly completed 4th generation light source (HEPS) of 6 GeV at IHEP Huairou campus in Beijing (2025). In terms of the international collaboration with USA, especially with SLAC, Wolfgang K. H. Panofsky received the International Science and Technology Cooperation Award of China in 2000 for his collaborating contributions to BEPC.
\par
In the early 1980s, US President Ronald Reagan proposed the Strategic Defense Initiative (SDI), popularly known as the "Star Wars", and the free electron laser technology, invented by John Madey of Stanford university at the High Energy Physics Laboratory (HEPL) in 1970s with a 1.3 GHz superconducting accelerator of 24MeV, was regarded as a potential candidate. In 1986, after a visit to John Madey's FEL facility at HEPL of Stanford university, Jialin Xie (an early member of HEPL in 1952) proposed the Beijing Free Electron Laser Project (BFELP) of a 10.65 $\rm \mu m$ wavelength infrared FEL based on the first 30 MeV S-band electron linac in China developed by him in the 1960s. In June 1986, when I started to study towards the Ph.D. with Jialin Xie, my research work is to develop a Madey-Westenskow type thermionic cathode S-band rf gun\cite{{Madey}} injector system with an alpha magnet adapting to the Chinese industrial technologies to ensure the high beam quality for the BFELP to lase\cite{BFEL}\cite{BFEL2}\cite{Xierfgun}. Thanks to J. Madey and Westenskow's helpful information, the BFELP rf gun has been put to operation in 1988 and the commissioning results were shown to Michel Davier, the director of LAL/Orsay, during his first visit to IHEP, an important visit for starting the fruitful collaboration between IHEP and LAL\cite{Davier} afterwards till now. Among the rf guns, the thermionic cathode ones are the most difficult to operate due to the back-bombardment electrons at the cathode. Thanks to the invention of rf gun technologies by Madey and Westenskow at Stanford University, and the photo cathode technologies by Fraser, et al. at LANL\cite{Fraser}, nowadays, all the rf guns are photocathode ones\cite{RFgun1}\cite{Thesis}\cite{TWrfgun}\cite{RFgun}. 
The BFELP is the third linac based lasing FEL in the world after the CLIO's lasing at the LAL in 1992, and the first lasing FEL in Asia in 1993 (moved to the museum of IHEP since 2026), which is followed by other FEL user facilities later, such as the DCLS (300 MeV) in Dalian in 2018, the SXFEL (800 MeV) in 2020 and the SHINE (8 GeV) to be completed in 2027, with the latter two located in Shanghai. With his important contributions, Jialin Xie received the National Scientific and Technology Progress Top Prize in 2011, and the IPAC (Asia) highest prize is named as "Jialin Xie Prize".  
\par
Concerning the high energy accelerator in the world in the 1980s, the 87 km circumference and $\sqrt{s}=40\  \rm TeV$ Superconducting Super Collider (SSC) site was formally chosen to be in Texas in 1988, and many Chinese colleagues joined the project mainly on the machine designs, such as lattice design, dynamic aperture optimizations and beam-beam effect studies, etc with Maury Tigner, Alex Chao, and Steve Peggs, etc. As for lepton colliders, the Stanford Linear Collider (SLC) at SLAC and the 27km circumference Large Electron Positron Collider (LEP) at CERN, observed their first Z boson events in April and August, 1989, respectively. The success of the SLC enhanced the linear collider activities in the following decades to the present day.
\par
\section{The 1990s}
For electron positron colliders to go higher energies beyond 500 GeV, one has to  avoid the synchrotron radiation energy losses in circular colliders by adopting linear collider schemes, first proposed by Maury Tigner in 1960s\cite{Tigner}, which was followed later by different proposals, such as VLEPP 1978 (BINP/Novosibirsk), CLIC 1985/86 (CERN), JLC 1986/87(KEK), NLC 1990/91(SLAC), SBLC 1992 and TESLA 1992 (DESY), with different technologies and rf frequencies ranging from 1.3 GHz to 30 GHz .
My research works at LAL/Orsay, France, both for Ph.D (with L. Le Duff as tutor)\cite{Thesis} and the Habilitation obtained in 1996\cite{Habi} were therefore firstly focused on linear accelerator structures, beam dynamics and linear colliders\cite{Freq}\cite{Linac}\cite{Couplings1}\cite{Couplings2}\cite{Couplings3}\cite{Wakes1}\cite{Wakes2}\cite{Emittance}, and specifically, on the SBLC\cite{Fundamental}\cite{Demi}, on TESLA\cite{TESLA}, on CTF2 and CTF3 of CLIC\cite{CTF2}\cite{CTF3}, on NLC at SLAC in 1999 invited by R. Ruth, and also on the halo formations in high current proton linacs\cite{Halo1}\cite{Halo2}, such as in the superconducting proton linac of the European Spallation Neutron Source (ESS)\cite{ESS}. Among all the linear collider proposals, TESLA was the only one based on the superconducting technology (1.3GHz) and TESLA Collaboration was formed in 1992 accompanied by the TESLA Technology Collaboration (TTC)\cite{TTC}. It was during the LC93 workshop at SLAC in Oct. 1993, that the bad news of stopping the SSC\cite{SSC} was announced to the participants by Gregory A. Loew of SLAC, a big shock to everyone, of course. Fortunately, the LHC at CERN continued as a successfully completed project afterwards with the discovery of the Higgs boson on July 4, 2012. In my opinion, It is arguably the most important scientific achievement of human beings and it deserves the starting year of a scientific calendar, Anno Higgs (AH)\cite{AH}. In the summer of 1996, invited by T.D. Lee, the director of the China Center of Advanced Science and Technology (CCAST), I gave a series of lectures in three days on future linear colliders to draw the attention of the Chinese high energy physics community to the linear collider designs and beam dynamics based on different technologies\cite{CCAST1996}. Aside from linear colliders, at LAL, my research efforts were also put on the high luminosity circular colliders, such as PEP-II (including visit-working on PEP-II in 2003 invited by John Seeman) at SLAC and KEK B Factory (upgraded later to Super KEK B operated in 2018)\cite{Seeman}, following the tradition of the circular electron positron collider studies and developments at LAL since the establishment of the Ada collaboration headed by Bruno Touschek and Pierre Marin started from 1962\cite{Review}, with deeper theoretical understanding of the relevant beam dynamics problems, such as bunch lengthening effects\cite{B1}\cite{B2}, 
beam-beam effects\cite{B-B1}\cite{B-B2}\cite{B-B3}, bunch transverse instabilities\cite{Tr1}\cite{Tr2}, and dynamic apertures in relation with chaotic motions\cite{DA1}\cite{DA2}, etc., as summarized in the publications\cite{LALRT}\cite{MPLA1}.
\par
Concerning the accelerators for nuclear physics, the highest designed voltage Tandem in the world, Vivitron, at Strasbourg in France, has met difficulties to reach its design goal of 35 MV, and as members of an external technical committee from the CNRS, headed by J. Le Duff, we found out that Vivitron could not surpass the voltage of 20 MV due to the sparkings on the supporting electrode bars by numerical simulations\cite{Vivitron}. Even Vivitron finally stopped operation in 2000 with the maximum stable operation voltage only at 20 MV instead of 35 MV as designed, the ambition and the genius engineering realization of Vivitron were still very impressive and respectful.  
\par
\section{The 2000s}
In addition to the various classical linear colliders, the long-term future for linear colliders beyond several TeV will surely be based on the novel technologies, such as plasma accelerators firstly proposed by T. Tajima and J. M. Dawson\cite{TD}, for example, as summarized both the traditional  and novel ones in the ICFA Beam Dynamic Newsletter\cite{ICFA-BD-32} together. After the important  breakthrough on the plasma acceleration technologies in 2004\cite{Nature4}, an international symposium on the laser-plasma acceleration was held in Nov. 2005, at CCAST\cite{CCAST2005}, followed by steadily growing plasma acceleration research activities with more young people's joining in this field in China together with important progresses based on both the beam and laser driven plasma accelerations, including positron acceleration and staging technologies, aiming for plasma acceleration based electron positron linear colliders in future\cite{Plasma}.
\par
In August 2004, at IHEP, ICFA announced the formal name of the future linear collider as the International Linear Collider (ILC), after adopting the recommendation from the ITRP (International Technology Recommendation Panel) headed by Barry Barish with the final choice of the 1.3GHz superconducting technology\cite{ICFA}. The ILC was formally launched in 2005 on the ILC workshop at Snowmass in USA, with the establishment of the ILC Global Design Effort (GDE) headed by Barry Barish. As the only GDE member from China and one of the conveners of the ILC damping ring, the Chinese team participated in wide-ranging and fruitful international collaborations between China and ILC, covering the ILC design\cite{ILCgao}, the damping ring designs\cite{Damping}\cite{Damping2}\cite{Damping3}, the ATF2 collaboration\cite{ATF2}\cite{Sha1} with the ATF2 beam line quadrupoles and dipoles fabricated by IHEP, polarized positron sources\cite{POSIPOL2011}, and the ILC 1.3 GHz superconducting rf technologies development with strong participation of the Chinese superconducting material fabrication industry\cite{Zong1}\cite{Zong2}. In Feb. 2007, the ILC Reference
Design Report (RDR) with the ILC 500 GeV cost of about 6.7 B USD for the accelerator was formally released during the ILC workshop at IHEP\cite{ILC2007}, and consequently, in Oct. 2008, I received a grant of 12.5 million RMB from IHEP as a special innovation program on an ILC 1.3 GHz superconducting test cryomodule and experimental test facility\cite{Gaorf}\cite{Module1}\cite{Module}, an important startup fund for the superconducting technologies R\&D at IHEP through strong ILC international collaborations with KEK\cite{IHEPLG}\cite{IHEPKEK}, Fermilab\cite{Fermi} and JLab\cite{JLab}, which have an important long-term impact on the superconducting rf technology rapid development in IHEP and China afterwards in general\cite{TTC2011}\cite{ASSCA2018}\cite{EP}, with the first IHEP 1.3GHz 9-cell SC cavity collected by the National Museum of China in 2026. In addition, through the ten-year-lasting ILC accelerator school, started from 2006, young generation of accelerator physicists and engineers have been trained both with quality and quantity worldwide\cite{School} on detailed linear collider accelerator physics and subsystems\cite{ICFA-BD-54}. 
\par
As for the BEPC upgrade project in 2000s, BEPCII, a double ring collider design, it was equipped with the final focus superconducting quadrupoles (from BNL) and 500 MHz superconducting rf acceleration cryomodules (from Japan), with its designed luminosity of 100 times of that of BEPC, i.e., $L=\rm 10^{33}\ \rm cm^{-2}\rm s^{-1}$ at the beam energy of 1.89 GeV. BEPCII started the construction in April, 2004 and was put to the physics operation in July 2009. Compared with the original design, it is suggested that the $\beta_y$ at the interaction point (IP) and $\sigma_z$ should be reduced from $\beta_y=\sigma_z=1.5$ cm to $\beta_y=\sigma_z=1.2$ cm\cite{SunGao1}\cite{SunGao2}, which were the cases in April, 2016, when BEPCII reached the design luminosity goal of $L=\rm 10^{33}\ cm^{-2}\rm s^{-1}$ at 1.89 GeV\cite{{BEPCII-CEPC}}.       
Due to the important international collaboration contributions to BEPCII, the Shanghai light source, and ILC collaborations in China, Shin-ichi Kurokawa of KEK received the International Science and Technology Cooperation Award of China in 2012, and I was honored to succeed Shin-ichi Kurokawa as the chair of the Asian Linear Collider Steering Committee (ALCSC) appointed by ACFA in June 2010\cite{Chair}.
\par
\section{The 2010s}
Parallel to LCWS2010\cite{LCWS2010} held from March 26-30, 2010, in Beijing, the LHC at CERN has its first collision\cite{LHC} at $\sqrt{s}=7$ TeV on the closing day of LCWS2010, March 30, 2010, an exciting day after long years efforts and waiting since the historical stop of SSC in Oct. 1993. After the various hints of the Higgs discovery at the end of 2011\cite{Higgs1}, the Higgs boson was finally discovered on July 4, 2012\cite{Higgs2}\cite{Higgs3} announced at ICHEP2012, Melbourne, Australia, July 4-11, 2012, 50 years after the theoretical predictions. Due to the relative low value of the Higgs mass of about 125 GeV, circular Higgs factories become possible in addition to linear colliders, such as ILC and CLIC, and during a coffee break at ICHEP2012 in Melbourne, Weiren Chou, Kaoru Yokoya and myself discussed the urgent organization of an ICFA beam dynamics workshop on accelerators for a Higgs Factory: Linear vs. Circular (HF2012) at Fermilab in Nov. 2012. With the supports from ICFA and the Fermilab director, Pier Oddone, the workshop was quickly approved, Nov. 14-16, 2012, with the organizing committee members composed of: Alain Blondel (CERN), Alex Chao (SLAC), Weiren Chou (Fermilab), Jie Gao (IHEP), Daniel Schulte (CERN), and Kaoru Yokoya (KEK)\cite{HF2012}.
\par
With the new input of the Higgs discovery, during the meeting of China's high energy physics strategic development held on Sept. 13, 2012, in Beijing, a circular electron positron Higgs factory (CEPC) followed by a proton proton collider (SppC) in the same tunnel were proposed\cite{YFWang}, with the first preliminary design parameter presented on Oct. 8, 2012 at IHEP, and later presented at the HF2012 in Nov. 2012 at Fermilab for the first time internationally, which was included in the summary report of the HF2012\cite{Higgs}. To memorize the date of the CEPC-SppC proposal, the CEPC-SppC kick-off meeting was held on same day, Sept. 13, in 2013 in Beijing\cite{Kickoff}. As for CERN, the FCC was proposed in 2013 after the HF2012 and the kick-off meeting of the FCC was held in 2014\cite{FCC}. Recalling the BPS project proposal in 1970s, for the first time, the CEPC-SppC proposals have targeted the high energy development frontier worldwide 50 years after. 
\par
In terms of the CEPC accelerator in the Conceptual Design Report (CDR) phase, much efforts have been put to the collider and booster lattice designs and dynamic aperture optimizations with fruitful international collaborations\cite{DAWS}\cite{ICFA-BD-71}, and the CEPC accelerator and the detector CDR were completed in 2018\cite{CDR}\cite{Courier18}
\cite{AAPPS20}. 
In the same year of the CEPC kick off meeting, the ILC GDE team completed the ILC Technical Design Report (TDR) in June of 2013\cite{ILCTDR}.
\par
In addition to the Higgs boson discovery in 2012, the gravitational wave was discovered on LIGO in USA in 2016\cite{LIGO}, hundred years after the theoretical prediction by A. Einstein, and the two important doors to the unknown mysteries of the universe of the extremely small and the extremely large are widely open, just as discussed in a connection between Steven Weinberg and China Science and Technology Museum in 2020 to the general public, especially young generations, with the title of "The very large and the very small"\cite{Weinberg}.
\par
\section{The 2020s and beyond}
Ten years after the ILC TDR completion, the CEPC accelerator TDR was announced its completion on the 13th ICFA seminar at DESY in 2023\cite{ICFADESY}, the first TDR completed for circular Higgs factories after a series international reviews in Hong Kong, with the CEPC accelerator TDR formally published later in 2024\cite{TDR}\cite{Courier23}, and the CEPC accelerator entered Engineering Design Report (EDR) phase from Jan. 2024\cite{EDR}. Concerning the CEPC detector reference TDR, it is completed in 2025\cite{RefTDR}, which was later named as AGORA, a detector proposal for both CEPC and FCCee in 2026. The timeline for the CEPC EDR is to complete around 2027 and prepare for the application to the Chinese government for the 16th five-year-plan (2030-2035) to start the construction and beyond as a long term vision\cite{Vision}. 
\begin{figure}[t]
\centering
\includegraphics[width=0.8\linewidth]
{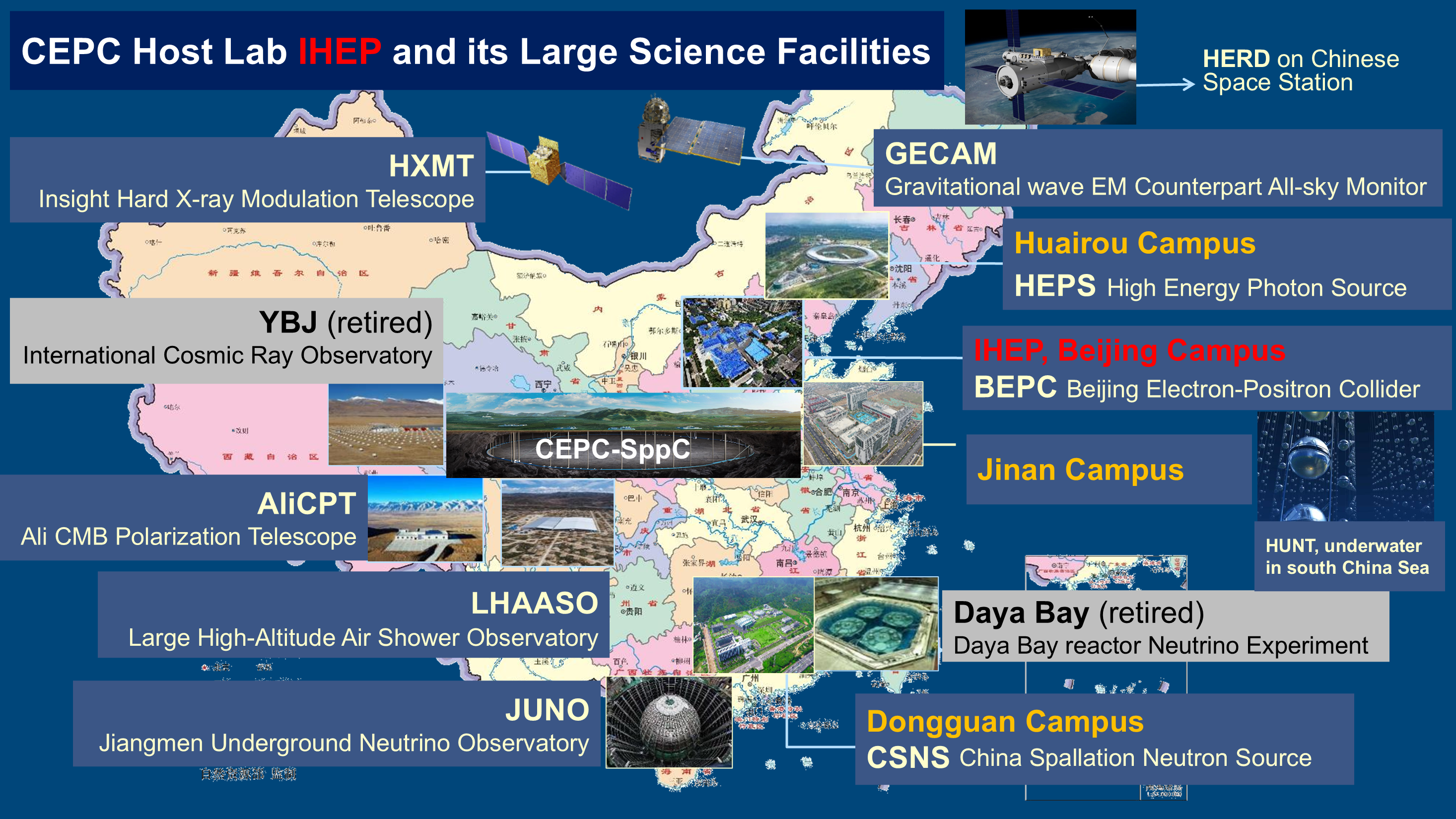}
\caption{\label{fig:2} The scientific facilities of IHEP, the host laboratory of the CEPC (Courtesy of IHEP).}
\end{figure}
\begin{table}[t] 
    \centering
    \begin{tabular}{|c|c|c|c|c|}
    \hline
       Project & Machine type & Location & Cost (B RMB) & Completion
        \\ \hline
      BEPCII-U&e+e- collider 2.8 GeV/beam
&IHEP(Beijing)&0.15&2025\\ \hline    HEPS&4th generation light source of 6 GeV&IHEP (Huairou)
&5&2025\\ \hline
       HALF& 4th generation light source of 2.2 GeV
& USTC (Hefei) & 2.8 &2028 \\ \hline
      SHINE
&Hard XFEL of 8GeV
&STU, SARI (Shanghai) &10&2027
        \\ \hline
      S3XFEL
&S3XFEL of 2.5 GeV
&Shenzhen IASF&11.4
&2031\\ \hline
HIAF
&Heavy Ion Accelerator Facility
&IMP, Huizhou
&2.8&2025\\ \hline
  
       CIADS
 &Nuclear waste transmutation
 & IMP, Huizhou
 &4& 2027 \\ \hline
       CSNS-II
&Spallation Neutron Source upgrade
&IHEP, Dongguan
&2.9&2029
        \\ \hline
    \end{tabular}
    \caption{The accelerator based large facilities' completion in China between 2025-2031 of total 39.05 B RMB.}
    \label{table:1}
\end{table}
\begin{figure}[t]
\centering
\includegraphics[width=1\linewidth]
{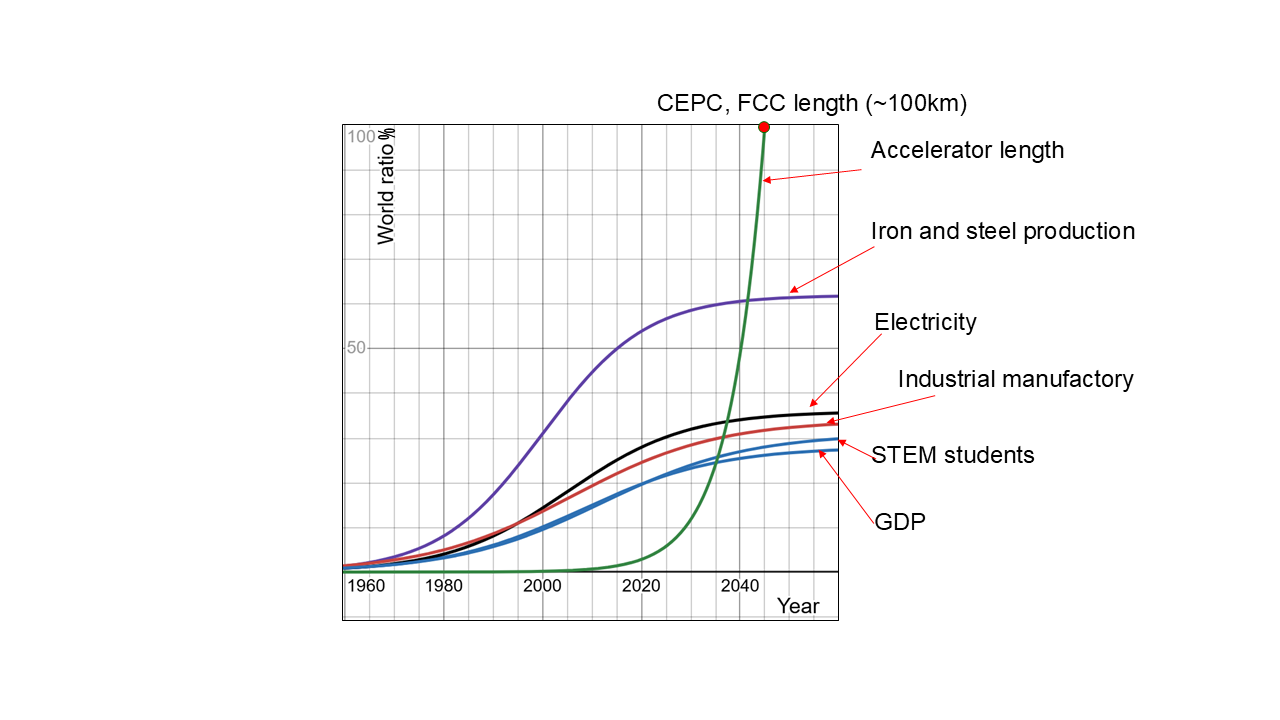}
\caption{\label{fig:1} China's key economical parameters' evolution history and the potential perspectives compared with those of the world.}
\end{figure}
As the CEPC host laboratory, IHEP, after more than 50 years development, its research scope and the facilities are shown in Fig. \ref{fig:2}, from the space to the underground, where the running BEPCII-U reached the design luminosity goal of $L=\rm 1.11\times 10^{33}\ cm^{-2}s^{-1}$ at the beam energy of 2.35 GeV in 2026, and a 10 times higher luminosity increase upgrade project, BEPCII-UP\cite{UP}, of $L=\rm 10^{34}\ cm^{-2}s^{-1}$ at the beam energy of 1.89 GeV, newly equipped with a damping ring, superconducting wigglers, and the crab-waist scheme, is under a feasibility design. The designed BEPCII-UP could have precise measurement of $R$ values at lower beam energies, such as 1 GeV among other physics goals. Concerning the accelerator based large science facilities funded in China within the last 10 years, the total investment went up to 39.05 B RMB, higher than the CEPC TDR cost of 36.4 B RMB, as shown in Table \ref{table:1}. As the CEPC host country, China's key economical parameters' evolution history and the potential perspectives compared with those of the world are shown in Fig. \ref{fig:1}.  All the above analyzed aspects form the solid bases for the CEPC's construction, operation, and the international collaborations with strong industry participation and contributions, such as the CEPC Industrial Promotion Consortium (CIPC), established in Nov. 2017. 
\par
As the largest collider in the world, after its first collision in 2010 with the fruitful scientific achievement afterwards, including the Higgs discovery, LHC stopped its beams on June 29, 2026 for a long shutdown (LS3) to execute its upgrade project, High Luminosity LHC (HL-LHC), with its luminosity goal of $L=\rm 7.5\times 10^{34}\ cm^{-2}s^{-1}$ at 
$\sqrt{s}=14$ TeV, and restart operation from 2030 till 2041 with the integrated luminosity goal of $\rm 3000 fb^{-1}$. As CERN Machine Advisory Committee (CMAC) member, following closely the HL-LHC project development, I feel that it is important to recall that the HL-LHC luminosity goal has been decided in 2010 (the same year as the LHC's first collision, this example could be taken as a rule of thumb for the sustainable planning of large-scale scientific facilities), and the preparation studies have been carried out since then through intensive international collaborations, including the in-kind contribution of the superconducting Canted-Cosine-Theta (CCT) magnets from China (the first in-kind contribution to CERN in the field of accelerator technology from China, headed by IHEP, accounting for 2$\%$ of the HL-LHC project), which was successfully completed in 2026\cite{CCT}. The newly signed MoU between CERN and CCICC (China-CERN Cooperation Institutions Consortium) on the HL-LHC collaboration in 2026\cite{CCICC} guarantees the long-term collaborations between CERN and Chinese high energy physics community, which has its regular annual CLHC workshops\cite{CLHC} since 2015. As
for the long term planning of CERN, in addition to the HL-LHC running plan till 2041, the FCCee project will be decided by the CERN council in 2028\cite{Council}, and the synergies and collaboration between CEPC and FCCee will be beneficial to the high energy physics community worldwide.
\par
\section{Discussions}
Apart from the establishment of the scientific instrumentation and facilities, such as various kinds of accelerators, based on the relevant technologies and experiments to explore the underlying principles of the nature, one has to try to find the theoretical paths, in one way or another, out of the quagmires, towards the representations of these principles to be verified and improved through experiments to approach the "truth" of the nature by always keeping the key spirits of independent thinking, freedom of thought, intuition, imagination and the judgment of beauty. Taking the long standing hierarchy problem as an example, we have proposed the Hierarchy equation in a heuristic way as expressed in Eq. \eqref{110}, with some Universe energy spectrum values expressed as follows\cite{Geometry}:
\begin{equation}
\xi = W\left(\sqrt{2}\frac{M_P}{v}\right)= W\left(2^{3/4}\sqrt{\frac{G_{\rm F}}{G_{\rm N}}}\right)
\label{110}
\end{equation}
with $\xi$ defined and solved as in Eq. \eqref{113}:
\begin{equation}
\xi =\sqrt{2}\frac{M_P}{M_s}=35.227 
\label{113}
\end{equation}
and
\begin{equation}
M_s=ve^{\xi}=\sqrt{2}\frac{M_P}{\xi}=4.898 \times 10^{17} \text{ GeV}
\label{114}
\end{equation}
\begin{equation}
m_1= ve^{-\xi}= \frac{v^2}{M_s}=1.24 \times 10^{-13} \text{ GeV}
\label{116}
\end{equation}
\begin{equation}
M_{\rm GUT}= \frac{M_s^2}{M_P}=\frac{2M_p}{\xi^2}=\frac{\sqrt{2}M_s}{\xi}=1.966\times 10^{16} \text{ GeV}
\label{118}
\end{equation}
where $W$ is the transcendental Lambert W function, $G_{\rm N}=6.709\times 10^{-39}\text{GeV}^{-2}$ and $G_{\rm F}=1.166\times 10^{-5}\text{GeV}^{-2}$, are the Newton and Fermi constants, respectively, the Planck mass $M_P=\sqrt{1/G_{\rm N}}=1.22\times 10^{19}$ GeV, the electroweak scale vacuum expectation value (VEV), $v=\sqrt{1/(\sqrt{2}G_{\rm F})}=246.22$ GeV, which is determined by the minimum of the Higgs potential $V(\phi)$,
$M_s$ is the string energy scale, $m_1$ is the lightest neutrino mass eigenstate (normal ordering), and $M_{\rm GUT}$ is the characteristic energy scale of the Grand Unification Theory (GUT). For the first time, within this heuristic geometric framework, we proposed the closed-form expressions for $M_s$, $M_{\rm GUT}$ and $m_1$ from the two well known constants, $G_{\rm N}$ and $G_{\rm F}$, and their determinations are important for the further theoretical and experimental investigations to the unknown Universe, from the extreme large to the extreme small. 
\par
\section{Conclusions}
Over the past five decades, we have experienced an extraordinary evolution of physics, accelerator technologies, and large-scale experimental facilities. As a personal account of this journey, from the early plans of the Beijing Proton Synchrotron (BPS) and the successful operation of BEPC/BEPCII, to the international collaborations on ILC, the success of the LHC, and the emergence of the circular Higgs factory (CEPC and FCCee, for example), it is evident that to make important fundamental progress in sciences (physics, specifically), such as the Higgs boson and gravitational wave discoveries, long-term planning and sustained efforts are required to foster theoretical imagination, drive technological innovation and industrialization, develop experimental facilities, and conduct experiments through international collaborations. With the discovery of the Higgs boson in 2012, the establishment of Higgs factories and beyond are inevitable and will surely be realized somewhere and someday in the world.
\par

\end{document}